# Degradation mechanisms of annealed GaAsPBi films grown by molecular beam epitaxy

C. Himwas [a], T. Wongpinij [b], S. Kijamnajsuk [c], C. Euaruksakul [b], P. Photongkam [b], M. Tchernycheva [d], W. Pumee [a], S. Panyakeow [a], S. Kanjanachuchai [a,*]

[a] *Semiconductor Device Research Laboratory, Department of Electrical Engineering, Faculty of Engineering, Chulalongkorn University, 254 Phayathai Road, Bangkok 10330, Thailand*

[b] *Synchrotron Light Research Institute (Public Organization), Ministry of Higher Education Science Research and Innovation, Nakhon Ratchasima 30000, Thailand*

[c] *National Metal and Materials Technology Center, 114 Thailand Science Park, Phaholyothin Road, Klong 1, Klong Luang, Pathumthani 12120, Thailand*

[d] *Centre de Nanosciences et de Nanotechnologies, UMR 9001 CNRS, Univ. Paris-Saclay, 10 Boulevard Thomas Gobert, F-91120 Palaiseau Cedex, France.*

[*] Email: songphol.k@chula.ac.th

# Abstract

GaAsPBi is a novel semiconductor that can broaden the bandgap range of III−V compounds, but its growth on GaAs(001) by molecular beam epitaxy is complicated by the presence of Bi. To avoid the nucleation of Bi droplets, the growth temperature must be low (<400°C), resulting in GaAsPBi films with poor photoluminescent yields. It is shown here that while post-growth annealing of GaAsPBi improves its optical quality, the GaAsPBi surface and the underlying GaAsPBi/GaAs interface undergo structural and chemical changes that limit the usefulness of annealing. Using synchrotron radiation-based spectromicroscopy, morphological and chemical changes on the surface are followed in situ, allowing the temperature limit to be estimated at ~510°C. Beyond this, the GaAsPBi film degrades, first by the nucleation of interfacial dislocations at ~520°C, then by the desorption of surface oxides at ~580°C, and by congruent sublimation of the film itself at ~670°C. The damages are spatially correlated and inhomogeneous, with areas above the dislocations being the preferential damage sites. These in situ observed events provide critical insights to the mechanisms and chronology of surface and interfacial degradation during high-temperature processing of GaAsPBi/GaAs structure, with implications for the process and device designs of heteroepitaxial III−V films prevalence in optoelectronics.

# Keywords

Annealing; In situ LEEM observation; Surface degradation; Oxide desorption; Interfacial dislocation; Congruent sublimation

# 1. Introduction

GaAsPBi is a novel III−V quaternary compound semiconductor with broad bandgap engineering and tunability properties [1]. The relatively late development of III−V compounds containing Bi as opposed to other pnictogens (N, P, As, Sb) stems from the difficulties in incorporating large Bi atoms into III−V lattices using commercial binary substrates, particularly GaAs. Pioneering work aiming to incorporate Bi into III−V lattices began with GaAsBi using molecular beam epitaxy (MBE) and metal-organic vapor phase epitaxy [2, 3]. GaAsBi films which are of high optical quality usually contain a small fraction of Bi (~ few per cent), and the bandgap tunability has been reported to be ~60-90 meV/Bi% [4]. Though films with higher Bi contents (up to 22% Bi) have been reported, they are not of high optical quality, judging from the low level or complete absence of photoluminescence (PL) from as-grown samples [5]. This is understandable since large Bi atoms cause high internal stress in the GaAsBi lattice, and a high percentage of Bi would be difficult to incorporate homogeneously—quite often high Bi % leads to phase separation and droplets [6]. To prevent this from happening, film growth involving a high Bi % must take place at low temperatures (~400°C) at the expense of film quality and the risk of structural degradation during post-growth annealing. One way to alleviate the internal stress in GaAsBi is to co-incorporate smaller atoms, particularly P, into the lattice, resulting in a quaternary compound with the general formula GaAsPBi. Nattermann et al. demonstrated such strain-balancing effects by showing that the addition of P induces a higher Bi % in the resulting GaAsPBi films which are also of high optical quality [7]. However, growth of III−V quaternaries having three species of anions is nontrivial and presents a challenge even to experienced growers. Usually a small lattice mismatch between the epilayers and the substrate remains after growth, putting limits to the thermal budget of subsequent processes since excess heat may disrupt the crystalline structures and degrade the film’s surface and/or film-substrate interface.

Thermal annealing, either in vacuo or ex situ in a gaseous environment, is often conducted to improve the properties of many classes of materials including metals and semiconductors. And though annealing is generally beneficial for semiconductor crystals grown at conditions far from equilibria, if done inappropriately or even unintentionally (during device fabrication, for example) it can be detrimental. Since GaAsPBi belongs to a relatively new class of materials, annealing studies are lacking. This work aims to close this information gap by experimentally determining the beneficial and detrimental effects of in-vacuo and ex-situ annealing of MBE-grown GaAsPBi films. The origin of the improvement of the film’s optical quality, and the degradation of the film’s surface and interface after in- and ex-situ annealing are studied in detail using various surface techniques. These results would help guiding the crystal growth and device fabrication toward the ultimate aim of introducing GaAsPBi in optoelectronic devices, especially in high-efficiency multiple junction solar cells where 1-eV gap materials play an important role [8].

# 2. Experimental

GaAsPBi films are grown on epi-ready GaAs(001) by MBE. The growth chamber (Riber’s 32P) is equipped with standard sources for Ga, As, Bi and a decomposition GaP source for $P_2$ molecular beam. The growth typically begins by a thermal desorption of oxides at a substrate temperature $T_s$ ~600°C, followed by the growth of a 300-nm GaAs buffer layer at $T_s$ = 580°C, and a 200-nm GaAsPBi epilayer at $T_s$ = 380°C. The beam equivalent pressures (BEPs) of $As_4$, $P_2$, and Bi are 3.3E-6, 5.8E-7, and 5.0E-8 Torr, respectively. For Ga, the flux is set to a two-dimensional equivalent growth rate of 0.6 monolayer per second (ML/s) as calibrated during a GaAs homoepitaxy by reflection high-energy electron diffraction oscillations. The V/III ratio $BEP_{V/III} \equiv (BEP_{As4} + BEP_{P2} + BEP_{Bi})/BEP_{Ga}$ is 36. The GaAsPBi films are uncapped to allow surface analyses. The films are characterized by various techniques including a high-resolution X-ray diffraction, a differential interference contrast (DIC) optical microscopy, and a tapping-mode atomic force microscopy (AFM, Seiko’s SPA400). The composition of the grown film is estimated as $GaAs_{0.533}P_{0.419}Bi_{0.048}$ based on X-ray photoelectron spectroscopy (XPS) using GaAs and GaP surfaces as standards following our previous procedure [9].

The grown GaAsPBi films are then annealed under the flow of a hydrogen-containing gas which is known to neutralize many defects in Si and compound semiconductors alike [10]. To assess the optical quality, as-grown and annealed GaAsPBi films are characterized by low-temperature photoluminescence (PL). The sample is mounted in a cryostat and excited by a 532-nm solid-state laser. The PL is then dispersed by a grating spectrometer (Horiba’s iHR320) and detected by a cooled InGaAs detector via a standard lock-in detection. To allow meaningful comparisons, the same area of the sample is repeatedly probed after each annealing step, from a low annealing temperature $T_A$ of 400°C to a high temperature of 450, 550, 600, and 700°C in the stated order. This is conducted as follows. After each annealing cycle, the sample is transferred to the cryostat and aligned such that the same area on the surface is chosen to be excited by the laser and from which the PL is collected. Afterward, the sample is returned to the quartz tube for the next cycle. This procedure allows attributing the change in optical quality to the cumulated annealing, not to the sample inhomogeneities that may exist to some degree.

For each annealing cycle, the sample is placed in the middle of a quartz tube and heated up from room temperature at a rate of 10°C/min. When the temperature reaches 150°C, the forming gas (95% $N_2$, 5% $H_2$) flows in at a rate of 500 standard cubic centimeters per minute. There is minimal risk of oxidation during heating because from this point on the sample is bathed in a non-oxidizing ambient and though trace amount of ambient oxygen may remain the concentration would be too low. When the sample reaches a desired $T_A$, it dwells there for an hour before the heater power supply is turned off. The sample then cools down under the flow of the forming gas for another hour before the gas flow stops. The total time the sample spent under the forming gas is three hours. The temperature at the final stage of gas flow decreases to about 200°C. To allow safe handling, the sample cools further overnight in air. If the starting native oxides are intact, the overnight cooling would not result in surface oxidation. However, if the native oxides are thermally desorbed, particularly at the high temperature ends of the experiments ($T_A$ > 600°C), the surface would be oxidized by ambient air.

The GaAsPBi films are also subject to ultra-high vacuum (UHV) annealing. For this, the as-grown GaAsPBi/GaAs sample is mounted and annealed in a spectroscopic low-energy electron microscope (SPELEEM, Elmitec’s LEEM III) attached to a synchrotron beamline [11]. The setup allows radiative heating from the sample backside (GaAs) and simultaneous spectromicroscopy of the surface (GaAsPBi) using excitation from an electron gun or soft X-rays from the synchrotron. X-ray photoelectron spectroscopy and microscopic images formed from elastically scattered low-energy electrons (LEEM) and X-rays-excited photoelectrons (XPEEM) are combined to give a spatially-resolved chemical information that complements the PL data to yield valuable insights into the GaAsPBi surface and underlying GaAsPBi-GaAs interface at different stages of annealing.

# 3. Results and discussion

The results are divided into two main parts. Section 3.1 focuses on the impacts that ex-situ annealing has on the optical quality and surface of as-grown GaAsPBi films. The goals here are i) to establish whether and how much crystallinity can be improved using optical properties as a rough guide and ii) to estimate the maximum useful annealing temperature using macroscopic surface damage as a visual indicator. This temperature limit depends principally on the partial pressure of the forming gas, and partly on the presence of remnant molecules in the quartz tube. Thus, to obtain the intrinsic temperature limit and to study fundamental degradation mechanisms without the effects of forming gas, Section 3.2 details the key results obtained from the in-situ spectromicroscopy of GaAsPBi surface subject to UHV annealing.

## 3.1 Ex situ annealed GaAsPBi

Most of the GaAsPBi films, unless carefully calibrated and grown to achieve lattice matching with the underlying GaAs substrate [12], are partially strained with some noticeable dislocations. The AFM image of the surface in Fig. 1(a) shows stripes along the [110] direction. These stripes are surface undulations that arise from partial strain relaxation by misfit dislocation generation [13]. $\omega$-$2\theta$ XRD scan for the as-grown sample shows two peaks which correspond to average lattice constants 5.6535 Å for GaAs and 5.5050 Å for GaAsPBi; the latter is thus under tensile strain with ~2.6% lattice mismatch to the underlying substrate [12].

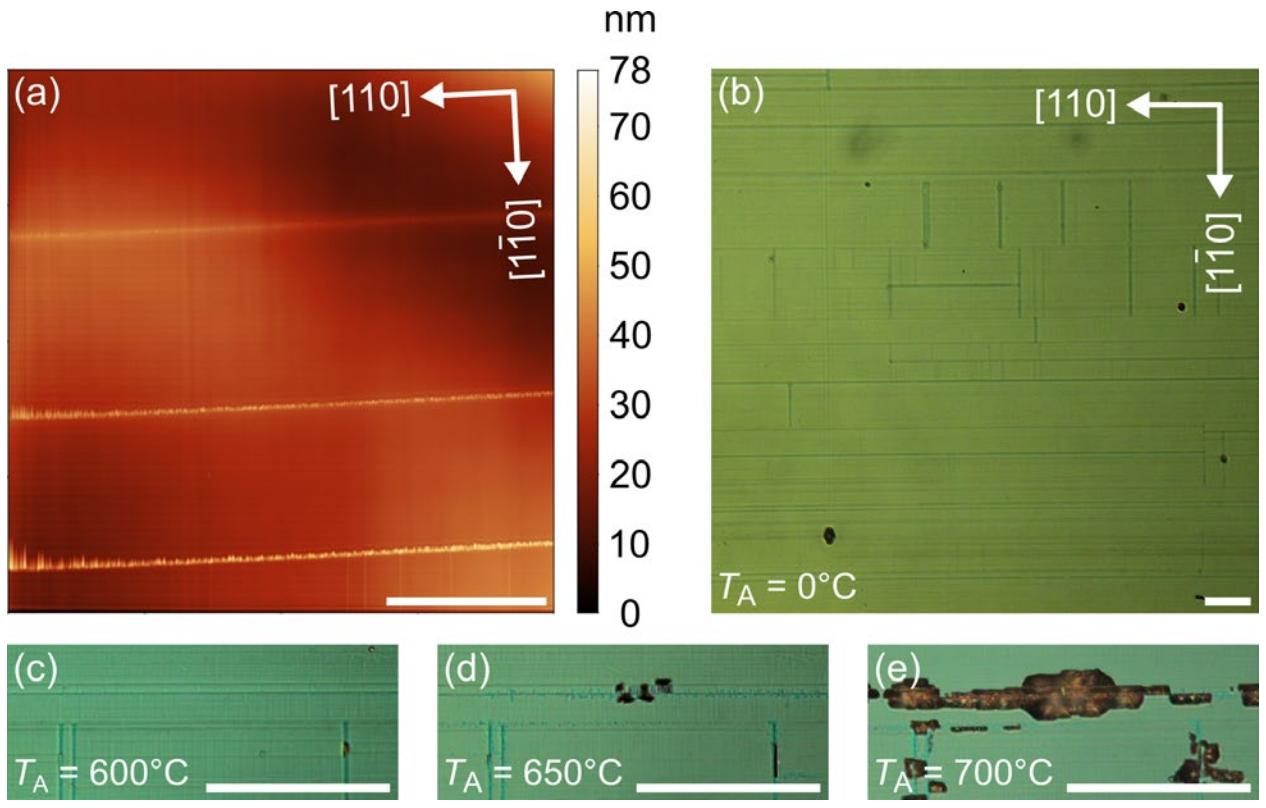

**Fig. 1** Surface morphology of as-grown and annealed GaAsPBi. (a) AFM and (b) DIC images of as-grown surfaces. DIC images of the same surface region after ex-situ annealing under a forming gas at (c) 600°C, (d) 650°C, and (e) 700°C. Scale bars: (a) 5 µm, (b-e) 50 µm.

Strains on the two sides of a dislocation or a stripe have opposite signs: one side is under tension, while the other side is under compression [13]. This affects the incorporation of adatoms, especially Bi, during the growth, resulting in an in-plane compositional inhomogeneity around the vicinity of dislocations [6]. Figure 1(b) shows the optical microscope (OM) image of a typical area on the surface. Dislocations which appear in the OM image as stripes along the [110] direction can be seen, in agreement with the AFM image. Moreover, the lower magnification of OM reveals orthogonal dislocations or stripes along the $[1\overline{1}0]$ direction. Thus, the surface may exhibit a cross-hatch pattern (CHP), a stripes pattern, or even no pattern, depending on the field of view and magnification.

Dislocations in crystals are generally undesirable because even though dislocated areas can be optically active, their emission wavelength is different from non-dislocated areas and their emission efficiency is not high due to the propensity of dangling bonds to trap carriers, reducing radiative recombination. A simple remedy exists by means of ex-situ annealing often employed to improve the optical quality of low-temperature grown films, but annealing studies of GaAsPBi films have not been reported due to the relative immaturity of this class of material. Thus an optimum annealing temperature is not known, though a possible range can be established by visual inspection of the surface before and after each annealing step.

The results are presented in Fig. 1 (c) – (e). Under optical microscopy, it is found that, overall, the surface appears unchanged up to $T_A$ = 600ºC as shown in Fig. 1(c) where the CHP and the denuded regions are visually indistinguishable from the starting, unannealed surface in Fig. 1(b). At $T_A$ = 650ºC, however, blisters form along [110] and $[1\overline{1}0]$ stripes as shown in Fig. 1(d). When $T_A$ increases further to 700ºC, the blisters expand along dislocation lines as shown in Fig. 1(e). Thus, ex-situ annealing under forming gas should be limited to ~600ºC to prevent surface damage.

The onset of surface degradation as observed by OM above coincides with the degradation of the film’s optical quality as measured by PL. Initially, as-grown GaAsPBi/GaAs structure is poorly luminescent since a relatively high laser power (~300 mW) is required to observe clear PL above the noise floor, the black spectrum in Fig. 2(a). This is in contrast to the low laser power of ~10 mW required to observe similar PL output from InGaAs/GaAs structure grown in the same MBE system and measured using the same setup [10]. The PL from as-grown GaAsPBi comprises multiple peaks centered at 1.45 eV (peak I), 1.35 eV (II), 1.17 eV (III), and 1.03 eV (IV). The

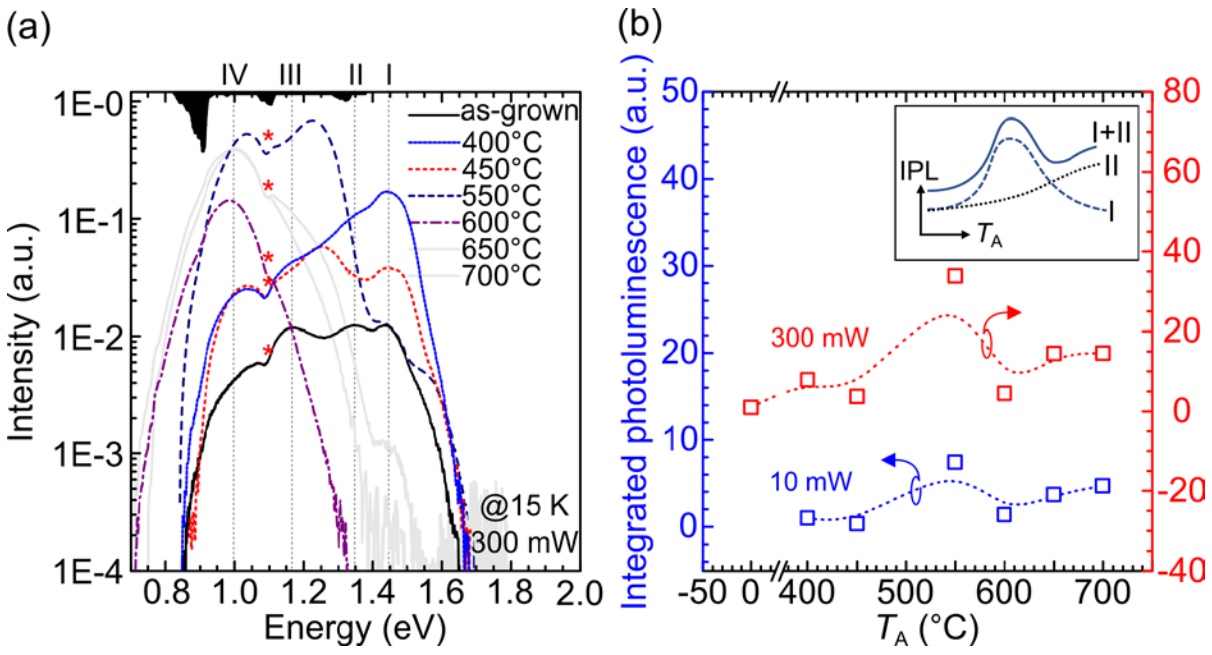

**Fig. 2** (a) Low-temperature (15 K) PL spectra of as-grown and annealed GaAsPBi. $P_{ex}$ = 300 mW. The upper, black-shaded spectrum is the atmospheric transmission reference. * indicates atmospheric absorption peak at ~1.08 eV. (b) Integrated PL intensity as a function of annealing temperature $T_A$. Similar non-monotonous trends are observed for low $P_{ex}$ of 10 mW (blue squares) and high $P_{ex}$ of 300 mW (red squares). Gray-shaded area refers to the high $T_A$ region where blisters are observed on the surface. The inset in (b) shows schematically the trends I and II (see main text) that combine to yield the observed variation of IPL with $T_A$.

assignment of peak IV is somewhat ambiguous because of the low intensity and the proximity to the atmospheric absorption peak at ~1.08 eV (see the inverted spectrum superimposed onto the top axis). This artificial absorption is systematically observed for all spectra at all temperatures, and though this is generally undesirable it serves well as an energy reference. The multiple luminescent peaks indicate that the emitting layer (GaAsPBi) is inhomogeneous: the stoichiometries along the CHP likely differ from those of the denuded regions. In other words, the GaAsPBi CHP film has spatially dependent energy gaps—similar to InGaAs CHP-based structures [14] and consistent with the spatially dependent phonon scattering data (Raman maps) [12].

When as-grown GaAsPBi is annealed at increasing $T_A$, its optical quality (PL) improves, but only up to a point. Figure 2(a) shows that upon annealing, the intensities of peaks I and II increase up to $T_A$ = 400°C, while those of peak III increases up to $T_A$ = 550°C, beyond which the intensities of the three peaks decrease and disappear or become barely noticeable towards the later stages of annealing ($T_A$ > 600°C). Yet peak IV, which is not resolved at the as-grown condition, becomes more pronounced after annealing and is persistent. The intensity of peak IV increases to its maximum at $T_A$ = 550°C, then slightly decreases when $T_A$ > 600°C before increasing slightly again toward $T_A$ = 700°C.

The effects of annealing on the overall optical emission efficiency of the GaAsPBi film (the integrated PL or IPL of all peaks) can be broadly visualized in Fig. 2(b) which plots IPL as a function of $T_A$ for two levels of excitation power $P_{ex}$: 10 mW (annealed) and 300 mW (unannealed and annealed). The two datasets are normalized to the condition with minimal measurable PL: $T_A$ = 400°C for $P_{ex}$ = 10 mW, and $T_A$ = 30°C (as-grown or unannealed) for $P_{ex}$ = 300 mW. The variations of IPL with increasing $T_A$ for both excitation powers follow similar, non-monotonous trends: the IPL first increases with $T_A$, reaching a maximum at 550°C, then decreases at around 600°C before slowly increases toward the highest annealing temperature of 700°C. The decrease at $T_A$ ~ 600°C is due to the drastic reduction of emissions from peaks I-III which coincides with the emergence of blisters along the CHP as previously shown in Fig. 1(c). The increase as $T_A$ approaches ~ 700°C is due solely to peak IV, and structurally to the denuded regions of the epilayer as the OM image in Fig. 1(d) earlier shows that the materials around CHP have deformed whereas the denuded regions remain intact.

The non-monotonous change of IPL with increasing $T_A$ can thus be understood by considering the combined effects of two spatial-dependent trends schematically shown in the inset of Fig. 2(b). The first trend, the dashed line, is associated with the limited defected volumes along the orthogonal misfit dislocations (MDs) and has a bell curve. The emission from defected volumes rises with $T_A$, initially. This is due to the beneficial effects of $H_2$ penetrating, neutralizing defects and dislocations in the epilayer [10]. The benefits only exist up to a certain point because, at too high temperature, the material around the MDs becomes unstable as its constituent atoms gain sufficient thermal energy, causing the bonds to break and the compound to decompose. In short, the materials along the MDs (which are responsible for PL peaks I-III) disintegrate, which explains the intensity drop at high $T_A$’s (the right half of the bell curve). The released constituent atoms either form liquid droplets (in the case of low melting-point Ga) or evaporate from the surface (As, P, Bi).

The second trend, the dotted line, is associated with the denuded regions and increases monotonously with $T_A$. This is due to the beneficial effects of $H_2$ as described above, at least at low or intermediate $T_A$’s. At high $T_A$’s, however, hydrogen atoms are likely released as soon as they are captured by defects or dangling bonds. Yet PL continues to increase toward the highest $T_A$, suggesting a different mechanism may emerge to replace or add to the effects of $H_2$. It is known that given a sufficient thermal energy the interface between the epilayer and the substrate can become intermixed by anion exchange in mixed anion systems [15]. At high temperatures and atmospheric pressure, the thin surface oxides can still protect the surface, stabilizing it while anion exchange is taking place at the GaAsPBi-GaAs interface below. As a result, three changes likely occur: 1) the interface demarcation blurs (stoichiometry change is gradual), 2) the GaAsPBi epilayer becomes As enriched, and 3) the adjacent GaAs transforms into GaAsPBi, albeit at a different average stoichiometry from the original epilayer. This type of annealing-induced atomic exchange or intermixing is often reported in multi-cations/multi-anions III−V films [15, 16]. The second change (slight reduction of P and Bi in annealed GaAsPBi) can be noted in a small blue shift of peak IV in Fig. 2(a) as $T_A$ increases from 600 to 700°C. The third change increases the effective volume of GaAsPBi which accounts for the enhanced IPL as $T_A$ increases from 600 to 700°C.

The combination of the two trends, the solid line in the inset of Fig. 2(b), reflects the measured PL data in Fig. 2(b).

The ex-situ annealing experiments did not proceed beyond 700°C for two reasons. First, the surface that has been subject to $T_A \gtrsim 650$°C becomes too rough to be of use in planar processing. Second, it has been established earlier that once liquid Ga droplets form, it takes little extra thermal energy for them to become mobile, self-propelling and etching the surface. Such dynamics is prevalent on many III−V surfaces including GaAs [17], GaP [18], and InGaAs [19] and should also occur on GaAsPBi. Since roughening and the associated reduction in optical emission efficiencies limit the usefulness of the annealing process, it is important to detect the onset of the roughening process in situ under UHV which enables higher magnification studies via electron microscopy and intrinsic surface and interfacial degradation studies since the effects of the forming gas are absent.

## 3.2 UHV annealed GaAsPBi

UHV annealing differs in a few important aspects from ex-situ annealing in quartz tubes. Apart from the obvious effects of reduced chemical activity, the much lower pressure under UHV environments affords UHV annealed films a lower thermal budget to sublimate. In this section, as-grown GaAsPBi from the same MBE growth run is transported to a different facility and subject to UHV annealing and in-situ spectromicroscopy. The sample transfer without any dedicated surface protection inevitably leads to surface oxidation. The native GaAsPBi oxides can be thermally desorbed but they are surprisingly stable—so stable, in fact, that upon heating the partially relaxed GaAsPBi films undergo further relaxation by interfacial dislocation generation before the oxides are desorbed. Then after oxide desorption, the GaAsPBi film sublimates. The three significant events—interfacial dislocation generation, surface oxide desorption, and film sublimation—are observed in situ and chronicled in separate sections below.

### 3.2.1 Interfacial dislocation generation

After sample transfer from MBE to SPELEEM, as-grown GaAsPBi is heated from room temperature and its surface is imaged in LEEM mode. As annealing temperature $T_A$ increases, the surface morphology remains virtually unchanged until ~500°C. The starting morphology of GaAsPBi surface looks typically like those shown in Fig. 3(a). Cross hatches of lines and bands can be seen throughout. The [110] and $[1\overline{1}0]$ lines of dislocations making up the hatches may appear brighter or darker than the flat, denuded areas depending on the electron landing energy $E$.

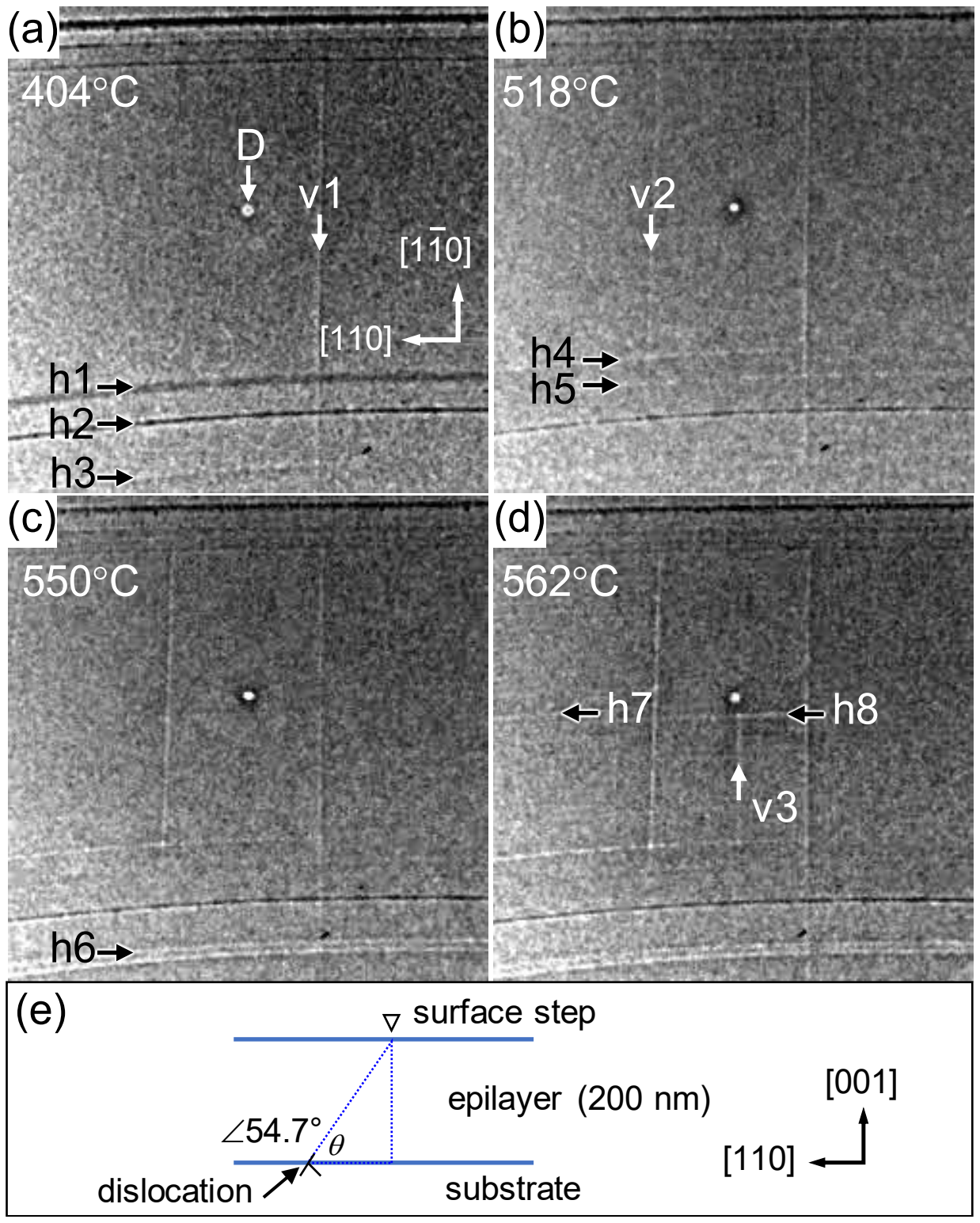

**Fig. 3** Dislocation generation in GaAsPBi films during vacuum annealing. LEEM images of the same region at increasing temperature from (a) 404°C to (b) 518°C, (c) 550°C, and (d) 562°C. The dislocations are orthogonal but appear distorted toward the lower left corner due to imaging optics. Main surface features as discussed in the main text are horizontal dislocations h1-h8, vertical dislocations v1-v3, and droplet D. (e) Schematic cross-sectional drawing showing a surface step and an associated buried dislocation at the GaAsPBi/GaAs interface. See also Video V1, Supplementary material.

The brightness of the lines/bands is thus arbitrary and not of main concern. Having said this, it should be noted that LEEM contrast associated with dislocations can arise from multiple factors including surface steps and topography, strain asymmetry, and workfunction or stoichiometric inhomogeneity [20]. These factors are not independent and the influence that each of them has on the reflected electrons intensity requires detailed ray tracing simulations [21] and is beyond the scope of this work. Instead, we focus here on the locations and dynamics of these lines as annealing proceeds. These lines decorate either the invisible (buried) misfit dislocations or the surface steps/undulation associated with dislocations that have threaded to and terminated at the surface. By observing lines on the surface, the locations of buried dislocations can be deduced to lie within ~120 nm from the apparent location in accordance with the threading geometry typical of zincblende crystals [22] shown schematically in Fig. 3(e).

The initial surface in Fig. 3(a), taken at 404°C, has many more [110] than $[1\overline{1}0]$ dislocations, which is a common observation in III−V heteroepitaxy due to asymmetric strain relaxation [23]. This type of surface was referred to as a cross-hatch pattern in the previous section. The horizontal dislocations h1-h3, vertical dislocation v1, and droplet D are as-grown structures, which are present before annealing. As $T_A$ increases, the first noticeable change occurs at ~518°C as shown in Fig. 3(b) when new vertical (v2) and horizontal (h4, h5) dislocations emerge (see Video V1, Supplementary material).

There are many ways for dislocations to be generated [24]. Our main focus here is v2, h4 and h5, all of which result from strain relaxation by the generation of misfit dislocations (MD) and threading dislocations (TD) just like during crystal growth. v2, typical for an MD, is bound at both ends by horizontal dislocation lines, thus either end is the stress point that first relaxes and stretches toward the other end. At the intersection of two dislocations, the extended strain fields interact and, depending on the Burgers vectors (BV) of the two, the combined field may increase, decrease, or even disappear. Two approaching dislocations may thus attract, repel, or even annihilate each other [24]. This explains why v2 can be terminated by another dislocation.

h4 and h5 are typical of TDs. They appear at about the same time that h1 disappears. This suggests that h1 dissociates into h4 and h5. h1, due to the observable thickness in Fig. 3(a), is a band, not a single dislocation. Bands may arise from dislocation blocking when dislocations try to but cannot move past one another due to strain fields repulsion. Though bands maybe stable or metastable at low temperatures, the increased vacancies (from annealing) may move toward these bands and destabilize them. As a result, the dislocation band dissociates, and new dislocations often thread or glide in different planes to conserve the BV. Though it was mentioned earlier that the black/white contrast level in LEEM is not important because it is arbitrary, the relative change of contrast is important for glissile dislocations whose dynamics involve different planes (hence focal planes). In Figs. 3(a) and 3(b), it can be seen that h1 has the opposite contrast to h3, h4 and h5, thus the newly generated dislocations h4 and h5 must be in the same plane as h3. In lattice-mismatched III−V heteroepitaxy, it is commonly observed that mixed 60° dislocations nucleated at the interface tend to thread to the surface rather than into the substrate [25]. Thus it is most likely that h4 and h5 represent daughter dislocations that rise to the surface from buried parents (h1).

As $T_{\mathrm{A}}$ increases to 550°C, a new horizontal dislocation, h6 in Fig. 3(c), appears next to h3. Due to the limited field of view, the origin and end of h6 cannot be seen, however it may be concluded that h6 has the surface step/undulation similar to h3 due to the same contrast.

When comparing with ex-situ annealing discussed in the previous section, one main difference is clear: in-situ UHV annealing predominantly results in strain relaxation by dislocation generation whereas ex-situ annealing does not. This could be due to the passivation of dangling bonds (dislocation cores) and vacancies in ex-situ annealing by hydrogen atoms which could relieve internal strains.

The film continues to relax further by the same dislocation generation mechanism when further thermal energy is supplied. Figure 3(d) shows that when $T_A$ increases to 562°C more of the same types of dislocations emerge, with proportionally more horizontal (h7, h8) than vertical (v3) ones. As dislocation density increases, it becomes easier to see both ends of a dislocation segment. The most obvious ones are h8 and v3 in Fig. 3(d), which show that [110]-type dislocation can be terminated by $[1\overline{1}0]$-type, and vice versa.

When $T_A$ increases further, a drastic change of surface morphology occurs as a result of oxide desorption which is described next. Before doing so, it is important to note that the dislocation generation and dynamics reported above are viewed in real time which is only possible due to the fast integration time coupled with the large field of view of in situ LEEM. When crystallinity is affected, it could be argued that bulk techniques such as XRD could be used to also study such mechanisms. However, as Fig. 3 shows, interfacial relaxation occurs on a much shorter time scale than XRD’s alignment and data collection time which could be 10s of minutes, thus XRD or other techniques with long integration times and/or small fields of view could not yield the kind of insights described above.

### 3.2.2 Surface oxide desorption

Sustained UHV annealing between 570 and 580°C causes the oxides to desorb. When $T_A$ increases to ~570°C, the first sign of oxide desorption appears in the form of a dark area around the droplet D as shown in Fig. 4(a). As $T_A$ approaches 580°C, the area gradually darkens and clings to dislocation segments in the lower half of Figs. 4(b) and 4(c) taken 8 and 12 min, respectively, after Fig. 4(a). When $T_A$ dwells at 580°C, new dark areas emerge and expand along dislocation lines in both directions as shown in Figs. 4(d)-4(f). This darkening behavior is most consistent with the change of surface workfunction brought about by the sublimation of the native oxides (which are insulators) to reveal the underlying GaAsPBi surface (which is a semiconductor). To rule out other possible factors, $T_A$ is reduced to 410°C to halt the desorption process, and the partial oxide-semiconducting nature of the surface shown in Fig. 4(f) is chemically confirmed (see later). Afterwards, $T_A$ is ramped up from 410°C to 580°C to complete the desorption, resulting in smoother surfaces as shown in Figs. 4(g) and 4(h). Note that due to the long thermal time constants under UHV, the instantaneous temperatures shown in Figs. 4(g) and 4(h) may be lower than the set temperature (580°C). The overall morphological evolution in Fig. 4 (see Video V2, Supplementary material) represents the first in situ observation of preferential oxide desorption by dislocations on cross-hatched surfaces. This may have technological application since selective opening of windows on protective oxides is an important step preceding metallization necessary for making metal-semiconductor contacts in integrated circuits [26].

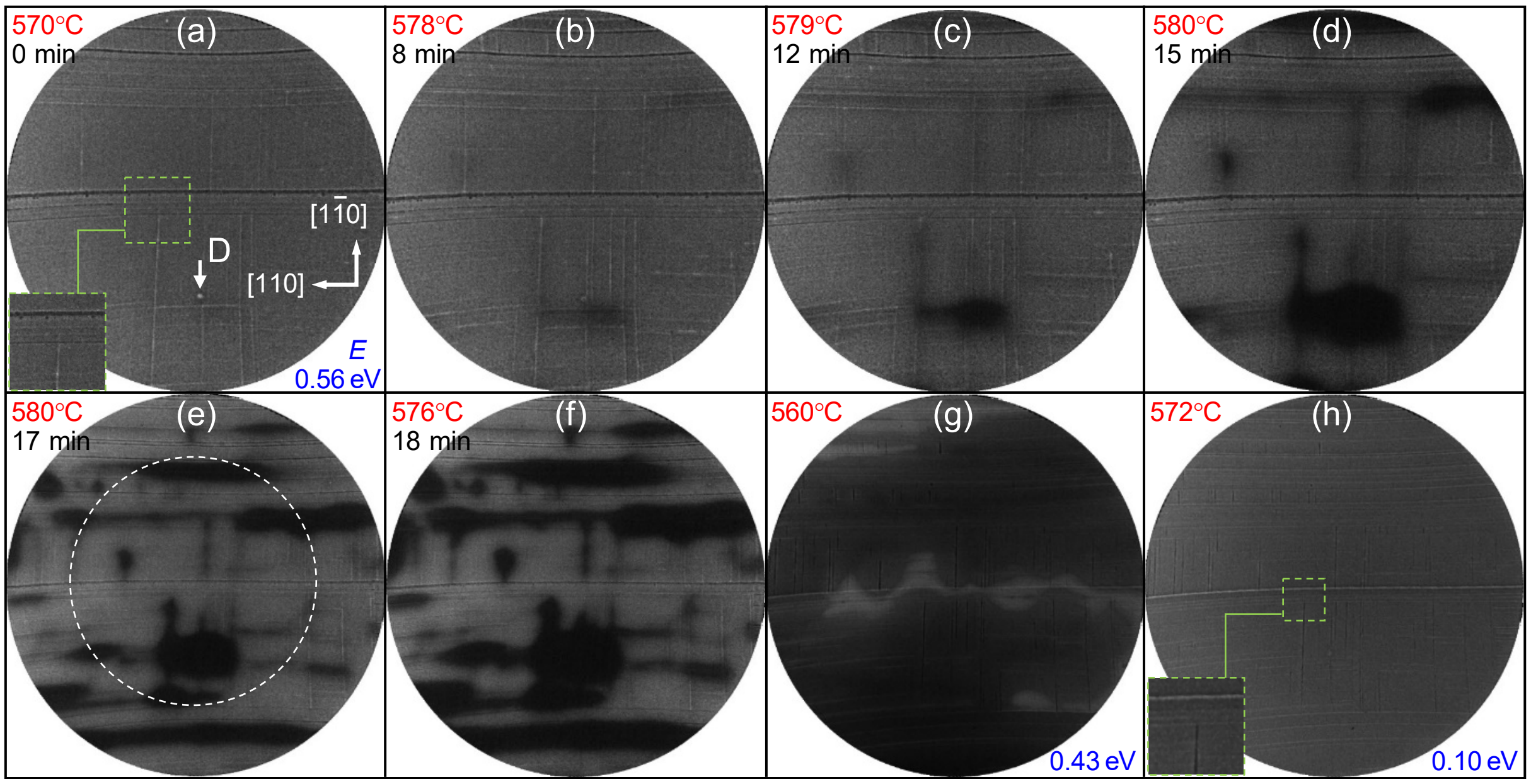

**Fig. 4** Desorption of native oxides on GaAsPBi as observed by in situ LEEM. The oxides slowly desorb starting from 570°C in (a) where a dark horizontal patch appears near the droplet D which becomes clearer as the temperature increases to 578°C in 8 min as seen in (b). While holding the temperature at ~580°C for ~10 min further, more dark patches along the [110] and $[1\overline{1}0]$ directions appear and broaden to coalesce as seen in (c-f). Desorption is halted for a few hours to allow chemical analyses (see Fig. 5). When desorption resumes, the dark areas expand to cover the surface (g) almost entirely and (h) ultimately entirely. The field of view of the upper row images (a-d) is 50 μm whereas those of the lower row (e-h) is 75 μm. The dashed circle in (e) indicates the boundary of the viewing field in (a-d). The landing energy of the imaging electrons is $E = 0.56$ eV in (a-f) but lowered to 0.43 eV in (g) and 0.10 eV in (h) to enhance electron reflectivity (image brightness) as more oxides desorb. The inverted contrasts of the orthogonal dislocations highlighted in the insets in (a) and (h) are due mainly to different objective currents: (a-f) 1541 mA, (g-h) 1515 mA. See also Video V2, Supplementary material.

To gauge chemical changes on the surface, XPS spectra are taken at intervals throughout the entire UHV annealing experiments, and the overall results are shown in Fig. 5(a). Before annealing (right after sample transfer into SPELEEM), an XPS spectrum of the initial, oxidized GaAsPBi surface is taken as a reference. Spectrum i in Fig. 5(a) identifies, from binding energies (BE), the following elements and core levels: Ga3*d*, As3*d*, Ga3*p*, P2*p*, and Bi4*f*. The presence of oxides can be confirmed for As3*d* and P2*p* from the resolved double peaks feature. For example, As3*d* in Ga-As bonds yields BE 41 eV whereas the chemically-shifted BE due to oxidation ($As_xO_y$) yields a higher BE of 45 eV [27]. Ga in GaAsPBi is also oxidized, but the double BE feature for Ga3*d* remains unresolved. For Bi4*f*, the doublet (159 eV, 164 eV) is due to spin-orbit splitting ($4f_{7/2}$, $4f_{5/2}$)—unrelated to oxides. Thus Bi oxides, if present, cannot be detected.

After partial oxide desorption and during the annealing pause ($T_A$ at 410°C), i.e. after Fig. 4(f), another XPS spectrum is taken. Spectrum ii in Fig. 5(a) now shows As3*d* having a single peak, indicating that $As_xO_y$-type oxides are no longer present. Bi4*f* also disappears from the surface, replaced by a much lower intensity Ga3*s* at BE ~160 eV. This suggests that the starting high Bi signal in spectrum i probably comes from non-bonded Bi atoms lying on the surface (Bi is a well-known surfactant [28]). These surface Bi atoms must have been lifted off by, or simply evaporate into vacuum together with, the $As_xO_y$-type oxides which explains the absence of Bi4*f* signals in spectrum ii, and subsequent spectra. Meanwhile, Ga3*d* and P2*p* are qualitatively unchanged, and the double P2*p* peaks become better resolved since both peaks are stronger than in spectrum i possibly because most volatiles that land on and stick to the surface during sample transfer have been driven off. The double P2*p* peaks indicate that $P_xO_y$-type oxides remain on the surface despite the absence of $As_xO_y$. This could mean that O atoms are transferred from As to P atoms which is energetically favorable because the bonding energy of oxygen with P (589 kJ/mol) is higher than those with As (484 kJ/mol) [29].

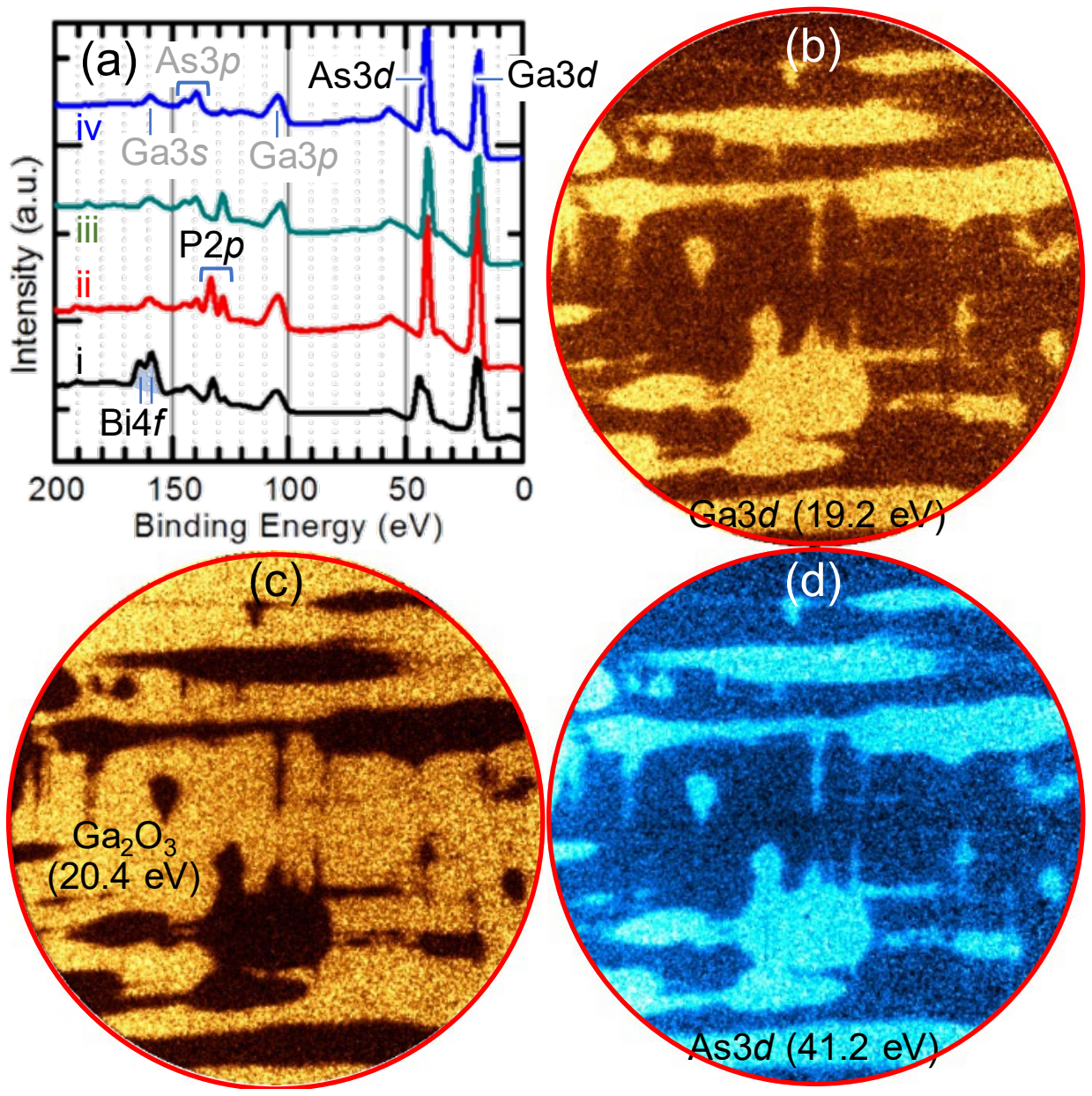

**Fig. 5** Chemical analyses of the GaAsPBi surface at different stages during vacuum heating. (a) Survey XPS of the surface before high-temperature heating (i), after heating until the oxides desorb partially (ii) or completely (iii), and after GaAsPBi is decomposed and the surface is populated by running droplets (iv). XPEEM images of the surface under partial oxide desorption (i.e. the LEEM image in Fig. 4(f)) taken at BE (b) 19.2 eV for Ga 3*d*, (c) 20.4 eV for chemically-shifted Ga 3*d*, and (d) 41.2 eV for As 3*d*.

Spatial confirmation of the partial oxide-semiconductor surface relies principally on Ga3*d* photoelectrons. Though the chemical nature cannot be spectrally resolved due to the near-merged double peaks around BE ~20 eV in Fig. 5(a), it is microscopically resolved via XPEEM. During the annealing pause, XPEEM images are taken at BE 19.2 eV (Ga3*d*) as shown in Fig. 5(b), 20.4 eV (oxide-shifted Ga3*d*) in Fig. 5(c), and 41.2 eV (As3*d*) in Fig. 5(d). The bright areas in Fig. 5(b) which correspond to nominal Ga3*d* are almost exact negatives of Fig. 5(c) whose bright areas correspond to chemically-shifted Ga3*d*, i.e. $Ga_2O_3$. Besides, the bright areas in Fig. 5(b) are almost an exact duplicate of Fig. 5(d). These suggest that the bright areas of Figs. 5(b) and 5(d) derive, respectively, from Ga and As atoms in GaAsPBi whereas the dark areas correspond to oxidized portions of the GaAsPBi surface.

When annealing resumes and oxide desorption is complete, i.e. after Fig. 4(h), another XPS spectrum is taken. Spectrum iii in Fig. 5(a) now shows P2*p* having a single peak. Only the low BE associated with nominal P2*p* remains; the high-energy BE due to $P_xO_y$ is gone. This means that the bright regions of the LEEM image in Fig. 4(f) and the XPEEM image in Fig. 5(c) correspond to $P_xO_y$-type oxides. Other core-level peaks in spectrum iii remain more or less the same as spectrum ii. The reasons for the absence of Bi4*f* signals in spectrum iii, from bonded Bi atoms in the film, are twofold. First, the surface may be losing or have lost a significant amount of Bi due to incongruent sublimation. Second, the Bi4*f* signals maybe present but are masked by Ga3*s*.

The final spectrum iv in Fig. 5(a) is taken at the end of the annealing experiments—after the GaAsPBi layer is also sublimated, and the surface is dominated by Ga droplets on GaAs. Thus P2*p* signals are no longer present in spectrum iv and only Ga- and As-related BEs are detected just like sublimated GaAs surfaces [12]. The sublimation of GaAsPBi is described next.

### 3.2.3 GaAsPBi film’s sublimation

If $T_A$ continues to increase after the protected oxides have been desorbed, then the exposed GaAsPBi surface will sublimate at some point. The congruent sublimation temperature $T_C$ of GaAsPBi is not known but estimates may be made from its binary components (GaAs, GaP, GaBi) and by virtues of lever rule. Since GaP has the strongest bonding among the three binaries, the upper limit of $T_C$ for GaAsPBi should be close to those for GaP which is ~680°C [30]. The lower limit, likewise, should be close to those for GaBi which has the weakest bonding among the three binaries, but the $T_C$ of GaBi has not been reported. Besides, Bi incorporation in the resulting GaAsPBi film is low (<5 %), thus the lower limit of $T_C$ for GaAsPBi is instead estimated from GaAs whose $T_C$ is 625°C [17].

With the range (625-680°C) in mind, $T_A$ is raised from the last temperature used for oxide desorption (580°C) to the upper $T_C$ limit while the surface is observed in situ in LEEM mode. Until $T_A$ ~670°C, the surface simply undergoes further strain relaxation, again by the generation of misfit dislocations, resulting in a dense network of cross hatches as seen in Fig. 6(a). Then $T_A$ is kept at ~670°C, and after about 5 min, vague droplets emerge all over the surface at about the same time as shown in Fig. 6(b). The droplets become larger and clearer after 10 min as shown in Fig. 6(c). Some running trails in the [110] direction can be seen. Finally, after 15 min, the droplets run rampant, etching the entire surface. Video V3 (Supplementary material) shows the surface evolution in Figs. 6(a)-6(d) in greater detail. These mobile droplets are Ga and previously observed on UHV-sublimated surfaces of GaAs [17] and GaP [18]. The SEM image in Fig. 6(e) shows a post-annealed surface populated by Ga micro- and nanodroplets.

Ga microdroplets are mobile and consume nanodroplets as they move. Prior UHV annealing experiments of III−V surfaces have shown that sublimating surfaces are often populated by highly mobile group-III droplets since group-V atoms/molecules ($As_2$, $As_4$, $P_2$) have much higher partial pressures and readily leave the surface. Sublimating GaAsPBi surface is no exception since Ga droplets with tails are found in abundance as shown in Fig. 6(d).

Bi droplets, much reported in low-temperature (< 400°C) MBE growth [31], are absent on the freely evaporating surface here because, at 670°C, the partial pressure of Bi is significant and Bi atoms readily leave the surface together with As/P dimers or tetramers. In fact, one way to remove Bi droplets during growth is to increase the temperature to 625°C [32].

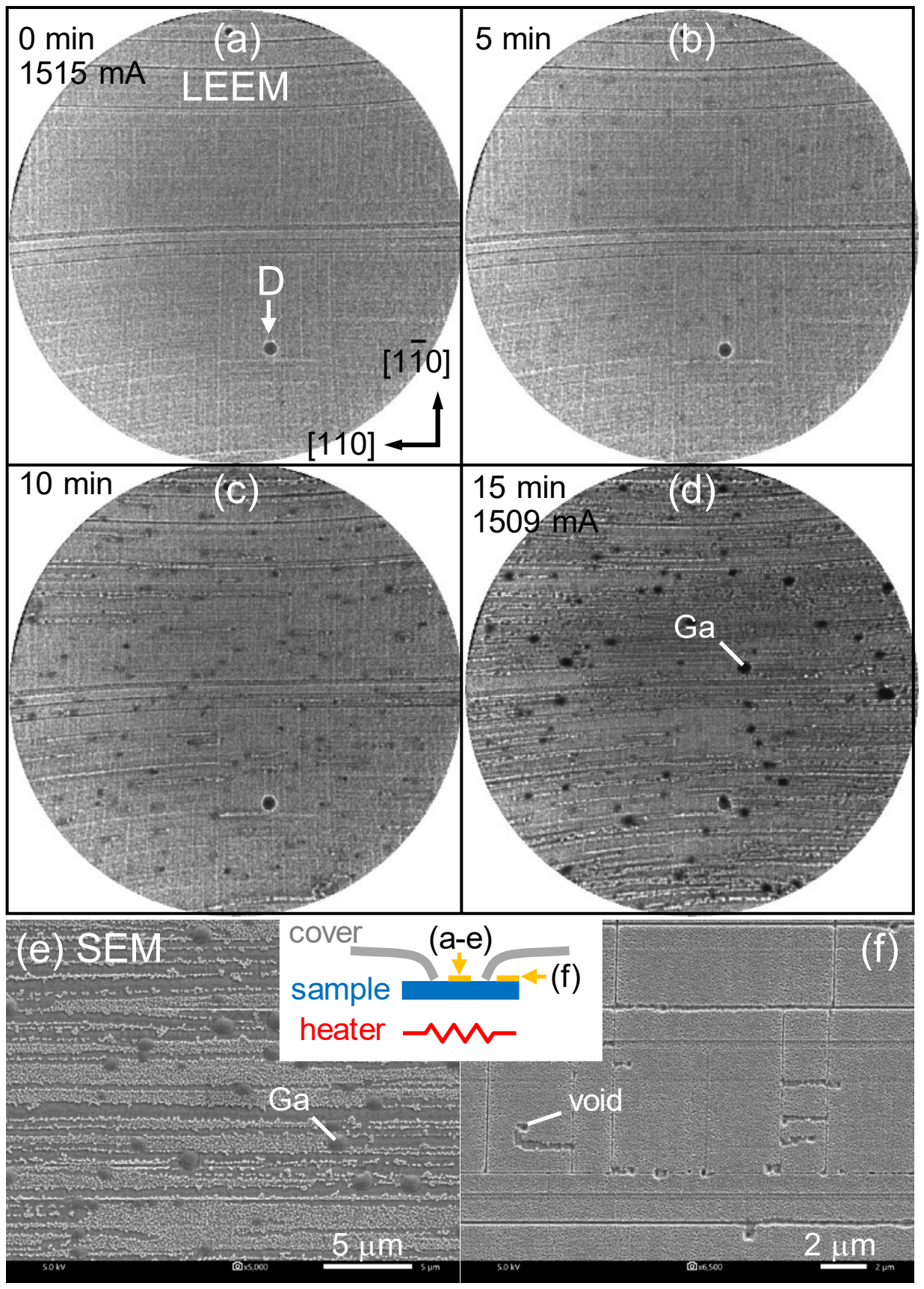

**Fig. 6** Decomposition of GaAsPBi. Same-area LEEM images of the surface when $T$ just reaches ~670°C (a), and after (b) 5 min, (c) 10 min, and (d) 15 min at the same temperature. Ex-situ SEM of typical areas (e) not under the cover and (f) under the cover. The schematic drawing in the inset illustrates the areas where images (a-f) are taken. See also Video V3, Supplementary material.

Surprisingly, in a different region, evidence of Bi droplets is observed. Remnants of self-propelled Bi droplets appear in Fig. 6(f) in the form of voids with tails. This feature is found on the same sample but in a different area from those in Fig. 6(e). To appreciate how this is possible it is necessary to understand the sample/holder geometry. The $1 \times 1$ $cm^2$ sample is fixed onto the holder by a Mo cover having a 5-mm diameter center hole, see picture in the inset of Fig. 6(f). The sample surface can thus be divided into two areas: the free area where materials evaporate directly into vacuum (Langmuir condition), and the covered area where materials leak into vacuum at much lower rates and the enclosed volume is near thermal equilibrium (Knudson condition). The Langmuir area results in Fig. 6(e), and the Knudson area in Fig. 6(f). The different results derive not only from the different physical boundaries but also from the different temperatures. Due to finite thermal gradients, from uneven heating by the coiled W filament, the middle of the sample (Langmuir area) is at a higher temperature than the edges (Knudson area). The Knudson area thus receives less heat and sublimated atoms/molecules are prevented from immediate departure as they linger in the small volume between the sample surface and the underside of the Mo cover. The exact temperature of the Knudson area is not known but should be within 50°C from the central Langmuir region.

The voids and tails in Fig. 6(f) indicate that the GaAsPBi film under the Mo cover has been sublimated and Bi is the only candidate atom that can form running liquid and later evaporate. Under the capped condition, Bi could condense and form liquid droplets which run and etch the surface. While running and etching, the Bi droplets incorporate Bi from the etched surface but at the same time a non-negligible fraction of Bi vapor leaks into vacuum. The balance of the two competing mechanisms dictates whether a Bi droplet would gain or lose mass with time. Evidently, for this specific condition, most Bi droplets cannot grow to a critical size that makes them run, and those that can tend to lose mass or shrink with time. Below a critical size [33], the Bi droplets stop running but Bi vapor continues leaking into vacuum. In the end, most Bi in the droplets is lost, leaving voids. The absence of Ga droplets on the covered surface indicates that Ga atoms remain in the film. And since Bi has been volatilized, the nominal stoichiometry of the film is GaAsP which is reasonable because GaAsP has a higher $T_C$ than GaAs. The pitted surface seen in Fig. 6(f) is thus due mainly to the voids vacated by the volatilized Bi atoms.

# 4. Conclusion

Annealing of GaAsPBi films grown on GaAs (001) by MBE is studied in detail. Ex-situ annealing under forming gas improves the optical quality of the low-temperature grown films without much affecting the surface flatness, provided that the annealing temperature $T_A$ does not exceed 600°C. A slight improvement in emission efficiency can be gained at the expense of local film damage around dislocations by increasing $T_A$ up to 700°C. The damages for ex-situ annealed sample differ from the degradation of in-situ annealed films. In-situ annealing shows that under UHV the films quickly degrade due to the rapid increase in interfacial dislocation density at $T_A$ ~520°C despite the presence of surface oxides which can withstand temperatures up to 580°C before desorption. The exposed GaAsPBi surfaces are then stable up to congruent sublimation at ~670°C, after which Ga droplets emerge, enlarge, run and etch the surface, preferentially along [110] dislocations. Though the temperatures reported for all these events depend on the stoichiometry of the GaAsPBi films, the mechanisms responsible for the surface and interfacial degradation, as well as the order of events, should be applicable to GaAsPBi films in general. As GaAsPBi is a relatively new class of quaternary III−V semiconductor, it is expected that its quality will be continually improved, and in- and ex-situ annealing will be important tools for achieving crystals with optical and electrical properties suitable for optoelectronic devices such as lasers, photodetectors and solar cells especially in the 1-eV region. Devices notwithstanding, the results establish two important aspects with regards to surfaces and interfaces. First, interfacial dislocations in heteroepitaxy can be imaged at micron scale in real-time via LEEM, in contrast to conventional transmission electron microscopy which dominates dislocation studies and mostly yields snapshots of crystalline defects at a much narrower field of view [24]. Second, selective opening of oxide windows can be accomplished via a bottom-up process perusing underlying dislocations, in contrast to the conventional top-down process of lithography using resists and etching. The availability of an alternative technique in the patterning of ultrathin oxide structures cannot be overlooked given the increasing importance of flat, two-dimensional materials and the requirement of thin gate oxides as a fundamental building block for field-effect based electronic devices.

# CRediT authorship contribution statement

C. Himwas: Investigation, Writing - Review & Editing. T. Wongpinij: Investigation. S. Kijamnajsuk: Investigation. C. Euaruksakul: Resources, Project administration. P. Photongkam: Resources. M. Tchernycheva: Validation, Writing - Review & Editing. W. Pumee: Investigation. S. Panyakeow: Resources. S. Kanjanachuchai: Conceptualization, Methodology, Investigation, Writing - Original Draft, Writing - Review & Editing, Funding acquisition.

# Declaration of Competing Interest

The authors declare that they have no known competing financial interests or personal relationships that could have appeared to influence the work reported in this paper.

# Acknowledgements

Access to Elmitec’s LEEM III system at Beamline 3.2Ub of the Synchrotron Light Research Institute (SLRI) is gratefully acknowledged. This work is funded by National Research Council of Thailand (N42A650261) and Chulalongkorn University’s Second Century Fund (C2F) for Postdoctoral Fellowship (C. Himwas).